\def\paperformat{usenix}
\def\paperauthors{show}
\ifdefined\paperauthors\else
  \def\paperauthors{show}
\fi
\def\showauthorsmode{show}
\def\hideauthorsmode{hide}
\newif\ifshowauthors
\ifx\paperauthors\showauthorsmode
  \showauthorstrue
\else
  \ifx\paperauthors\hideauthorsmode
    \showauthorsfalse
  \else
    \errmessage{Invalid paperauthors value: use show or hide}
  \fi
\fi

\ifdefined\paperformat\else
  \def\paperformat{usenix}
\fi
\def\acmformat{acm}
\newif\ifacm
\ifx\paperformat\acmformat
  \acmtrue
  \ifshowauthors\else\PassOptionsToClass{anonymous}{acmart}\fi
  \documentclass[sigplan,nonacm,10pt]{acmart}
  \renewcommand\footnotetextcopyrightpermission[1]{}
\else
  \acmfalse
  \documentclass[letterpaper,twocolumn,10pt]{article}
  \usepackage{usenix}
\fi

\newcommand{\sysname}{AgentENV}

\usepackage{epsfig,endnotes,subcaption}
\usepackage{tikz}
\usepackage{listings}
\usepackage{enumitem}
\usepackage{url}
\usepackage{etoolbox}
\usepackage{tabularx,booktabs,array,siunitx}
\usepackage{multicol}
\usepackage{multirow}
\usepackage{pifont}
\usepackage[skip=2pt]{caption}
\usepackage{xcolor}
\usepackage[most]{tcolorbox}

\ifacm
  \setlist[enumerate]{leftmargin=*}
  \setlist[itemize]{leftmargin=*}
  \makeatletter
  \patchcmd{\@mkauthors}{\begingroup}
    {\begingroup\let\@ACM@addtoaddress\@gobble
      \ifshowauthors\else\let\addresses\@empty\fi}{}{}
  \makeatother
\else
  \usepackage{amsmath}
  \usepackage{amssymb}
  \usepackage{amsthm}
  \usepackage{titlesec}

  \makeatletter
  \ifshowauthors
    \patchcmd{\@maketitle}{\vbox to 0.9in}{\vbox}{}{}
  \fi
  \makeatother

  \titlespacing*{\section}{0pt}{*2}{*0.8}
  \titlespacing*{\subsection}{0pt}{*2}{*0.8}
  \titlespacing*{\subsubsection}{0pt}{*1.5}{*0.8}

  \setlist[enumerate]{itemsep=0pt, topsep=2pt, leftmargin=*}
  \setlist[itemize]{itemsep=0pt, topsep=2pt, leftmargin=*}
\fi

\makeatletter
\renewcommand{\paragraph}{%
  \@startsection{paragraph}{4}%
  {\z@}{0.5ex \@plus 1ex \@minus .2ex}{-1em}%
  {\normalfont\normalsize\bfseries}%
}
\makeatother

\newcommand*\circled[1]{\tikz[baseline=(myanchor.base)] \node[circle,fill=.,inner sep=1pt] (myanchor) {\color{-.}\bfseries\footnotesize #1};}

\newcolumntype{C}{>{\centering\arraybackslash}X}
\newcolumntype{P}[1]{>{\centering\arraybackslash}p{#1}}

\newcounter{challenge}

\newcounter{insight}
\newcommand{\insight}[1]{%
  \par\smallskip\noindent
  \refstepcounter{insight}%
  \textbf{Insight~\theinsight: #1}\par%
}
\newcounter{requirement}
\newcommand{\requirement}[1]{%
  \par\smallskip
  \refstepcounter{requirement}%
  \textbf{Requirement~\therequirement: #1}%
}

\newtcolorbox{motivationtakeaway}{%
  enhanced,
  colback=black!3,
  frame hidden,
  borderline west={1pt}{0pt}{black!55},
  sharp corners,
  boxrule=0pt,
  boxsep=0pt,
  left=7pt,right=7pt,
  top=5pt,bottom=5pt,
  before skip=6pt,after skip=6pt,
  width=\linewidth
}

\begin{document}

\date{}

\title{\sysname{}: Scaling Execution Environments for AI Agents}

\ifshowauthors
\ifacm
  \author{Sixing Lin}
  \authornote{These authors contributed equally to this work.}
  \affiliation{\institution{Tsinghua University}\city{Beijing}\country{China}}
  \author{Jinqi Hua}
  \authornotemark[1]
  \affiliation{\institution{Tsinghua University}\city{Beijing}\country{China}}
  \author{Zhengyan Guo}
  \affiliation{\institution{Tsinghua University}\city{Beijing}\country{China}}
  \author{Jialiang Huang}
  \affiliation{\institution{Tsinghua University}\city{Beijing}\country{China}}
  \author{Linzhi Zheng}
  \affiliation{\institution{Tsinghua University}\city{Beijing}\country{China}}
  \author{Yongwei Wu}
  \affiliation{\institution{Tsinghua University}\city{Beijing}\country{China}}
  \author{Yingdi Shan}
  \affiliation{\institution{Tsinghua University}\city{Beijing}\country{China}}
  \author{Mingxing Zhang}
  \affiliation{\institution{Tsinghua University}\city{Beijing}\country{China}}
  \renewcommand{\shortauthors}{Lin et al.}
\else
  \author{%
    {\rm Sixing Lin\textsuperscript{*},
      Jinqi Hua\textsuperscript{*}, Zhengyan Guo, Jialiang Huang, Linzhi Zheng,}\\
    {\rm Yongwei Wu, Yingdi Shan, Mingxing Zhang}\\
    Tsinghua University%
  }
\fi
\else
  \author{}
\fi

\newcommand{\paperabstract}{\begin{abstract}

AI agents introduce a new class of cloud workloads that construct workflows at runtime, progressively modifying files, processes, and other environment state. Unlike conventional serverless workloads, agent environments must persist across operations with widely varying resource demands, forcing existing platforms to either retain underutilized resources or incur costly state transitions.
Our characterization of production workloads from a deployment serving tens of millions of rollouts at Moonshot AI reveals that environment state evolves incrementally, is accessed sparsely, and persists far beyond active execution.

These properties motivate \textit{state elasticity}: decoupling logical environment state from physical resources used to run it.
We present \sysname{}, a microVM-based sandbox platform that realizes state elasticity through a unified incremental representation of disk and memory state.
It preserves only modified state at each checkpoint, enables sandboxes to start and execute without downloading their entire disk and memory images upfront, and adapts physical resource allocation to workload demand.
Together, these mechanisms enable fast stateful execution and high-density sandbox hosting.

Compared with existing agent sandbox platforms, \sysname{} accelerates concurrent snapshotting by up to 14.3$\times$ and remote restoration and subsequent execution by up to 9.16$\times$. End-to-end experiments with real agent trajectories demonstrate 8.2--42.0$\times$ higher peak rollout throughput under a fixed memory budget, matching Docker's throughput while providing microVM isolation.

\sysname{} has been deployed at scale at Moonshot AI, serving tens of millions of rollouts for the training of Kimi K3 and K3.1, with sub-second sandbox startup and over 6$\times$ memory overcommit in production.

\end{abstract}
}
\ifacm\begin{abstract}

AI agents introduce a new class of cloud workloads that construct workflows at runtime, progressively modifying files, processes, and other environment state. Unlike conventional serverless workloads, agent environments must persist across operations with widely varying resource demands, forcing existing platforms to either retain underutilized resources or incur costly state transitions.
Our characterization of production workloads from a deployment serving tens of millions of rollouts at Moonshot AI reveals that environment state evolves incrementally, is accessed sparsely, and persists far beyond active execution.

These properties motivate \textit{state elasticity}: decoupling logical environment state from physical resources used to run it.
We present \sysname{}, a microVM-based sandbox platform that realizes state elasticity through a unified incremental representation of disk and memory state.
It preserves only modified state at each checkpoint, enables sandboxes to start and execute without downloading their entire disk and memory images upfront, and adapts physical resource allocation to workload demand.
Together, these mechanisms enable fast stateful execution and high-density sandbox hosting.

Compared with existing agent sandbox platforms, \sysname{} accelerates concurrent snapshotting by up to 14.3$\times$ and remote restoration and subsequent execution by up to 9.16$\times$. End-to-end experiments with real agent trajectories demonstrate 8.2--42.0$\times$ higher peak rollout throughput under a fixed memory budget, matching Docker's throughput while providing microVM isolation.

\sysname{} has been deployed at scale at Moonshot AI, serving tens of millions of rollouts for the training of Kimi K3 and K3.1, with sub-second sandbox startup and over 6$\times$ memory overcommit in production.

\end{abstract}
\fi
\maketitle
\ifshowauthors\ifacm\else
  \begingroup
  \renewcommand{\thefootnote}{\fnsymbol{footnote}}
  \footnotetext[1]{These authors contributed equally to this work.}
  \endgroup
\fi\fi
\ifshowauthors\else\hypersetup{pdfauthor={}}\fi

\pagestyle{plain}
\ifacm\else\begin{abstract}

AI agents introduce a new class of cloud workloads that construct workflows at runtime, progressively modifying files, processes, and other environment state. Unlike conventional serverless workloads, agent environments must persist across operations with widely varying resource demands, forcing existing platforms to either retain underutilized resources or incur costly state transitions.
Our characterization of production workloads from a deployment serving tens of millions of rollouts at Moonshot AI reveals that environment state evolves incrementally, is accessed sparsely, and persists far beyond active execution.

These properties motivate \textit{state elasticity}: decoupling logical environment state from physical resources used to run it.
We present \sysname{}, a microVM-based sandbox platform that realizes state elasticity through a unified incremental representation of disk and memory state.
It preserves only modified state at each checkpoint, enables sandboxes to start and execute without downloading their entire disk and memory images upfront, and adapts physical resource allocation to workload demand.
Together, these mechanisms enable fast stateful execution and high-density sandbox hosting.

Compared with existing agent sandbox platforms, \sysname{} accelerates concurrent snapshotting by up to 14.3$\times$ and remote restoration and subsequent execution by up to 9.16$\times$. End-to-end experiments with real agent trajectories demonstrate 8.2--42.0$\times$ higher peak rollout throughput under a fixed memory budget, matching Docker's throughput while providing microVM isolation.

\sysname{} has been deployed at scale at Moonshot AI, serving tens of millions of rollouts for the training of Kimi K3 and K3.1, with sub-second sandbox startup and over 6$\times$ memory overcommit in production.

\end{abstract}
\fi

\section{Introduction}
\label{sec:intro}

AI agents are becoming an important class of cloud workloads. They perform tasks through sequences of stateful operations such as editing code, installing dependencies, and running tests~\cite{yao2022react,jimenez2024swebench,merrill2026terminal}.
Each trajectory runs in an isolated, mutable environment that provides a clean context and contains agent-generated code and commands~\cite{huang2026deepseek,yan2026sandman}.
The environment retains state across steps, including files, installed packages, running processes, and their in-memory data.
Agentic reinforcement learning (RL) and parallel sampling amplify these workloads by launching many such trajectories concurrently: in our production deployment at Moonshot AI, each worker node handles thousands of environment creations and mid-rollout snapshots daily, with creation bursts reaching nearly two orders of magnitude above the mean.
At this scale, environment state and lifecycle management become first-class platform concerns.

\begin{figure}[t]
    \centering
    \includegraphics[width=\linewidth]{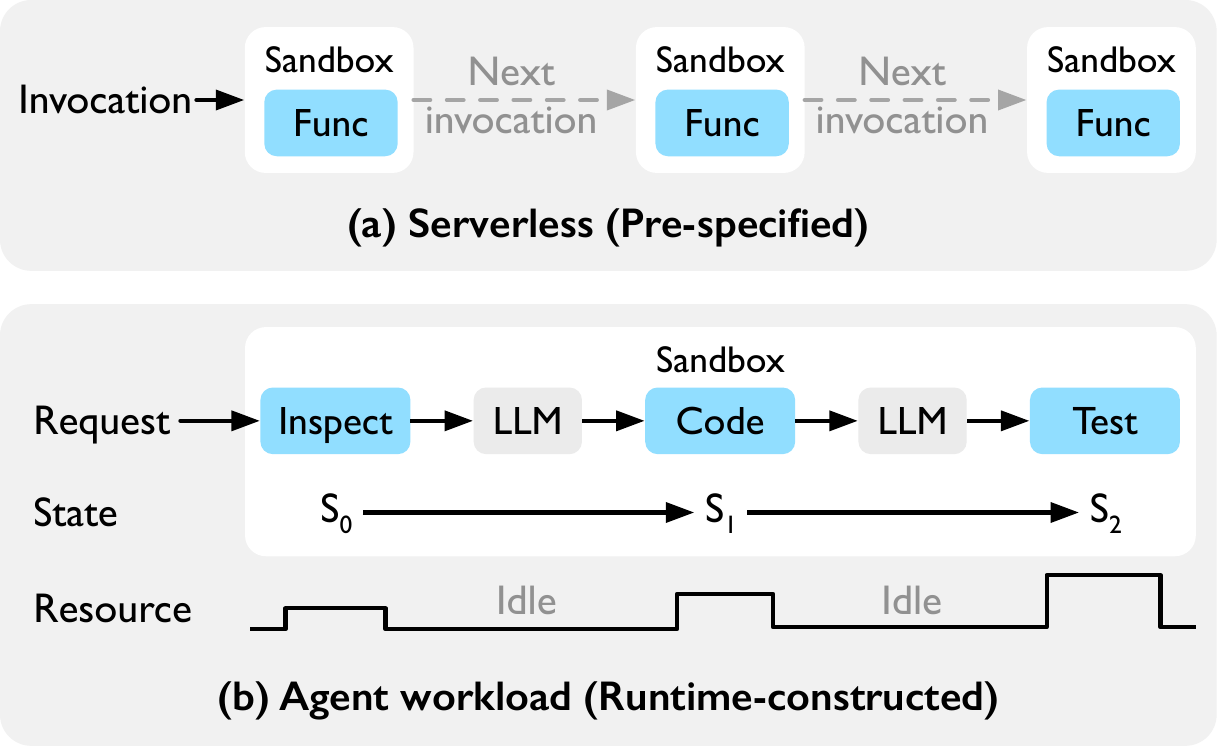}
    \caption{Serverless and agent workloads.}
    \label{fig:execution-modes}
\end{figure}

Serverless computing provides a natural starting point because it already offers elastic, on-demand execution: a platform allocates execution environments to invocations and manages their reuse and reclamation across requests~\cite{agache2020firecracker,shahrad2020serverless}.
However, conventional function-oriented serverless systems are designed for \textbf{pre-specified workflows}, in which application code or an orchestration specification defines the operations and their composition before execution begins (Figure~\ref{fig:execution-modes}a)~\cite{zhang2020beldi}.
Although runtime inputs may select branches and resource consumption may vary, each invocation explicitly defines a unit of resource allocation and reclamation.

Agent workloads instead follow \textbf{runtime-constructed workflows}.
The model selects successive operations based on tool outputs and environmental feedback, progressively modifying state that must persist across tool calls~\cite{yao2022react,huang2026deepseek}.
Execution demand varies substantially as the trajectory moves between lightweight inspection, compilation, testing, and waits for model responses (Figure~\ref{fig:execution-modes}b).
Environment lifetime therefore no longer coincides with that of its resource demands, breaking the alignment on which function-oriented serverless elasticity relies.
Mapping each tool call to an invocation requires carrying the evolving environment across invocations; mapping the entire trajectory to one invocation ties resources to environment lifetime rather than its execution demand.

Two resource-management strategies illustrate this tension.
Reserving fixed resources throughout the environment's lifetime wastes capacity: in production, per-environment CPU and active-memory peak-to-mean ratios reach 53.3$\times$ and 4.4$\times$ at the p90, with 81.0\% of sandbox-hours remaining below 5\% CPU and 20\% active memory, yet provisioning to average demand would starve intensive phases.
Saving state and releasing resources between operations avoids this waste, but repeated capture and restoration costs limit how frequently resources can be reclaimed.

Together, these limitations call for \textbf{state elasticity}: the ability to decouple an evolving logical environment from its physical resources, allowing the former to persist while the latter are dynamically allocated and released according to execution needs.
To make state elasticity practical, a platform must minimize the overhead of state preservation, provide low-latency access to saved state, and reclaim physical resources as execution demand subsides.

Realizing state elasticity requires rethinking how environment state is organized and accessed.
Assigning a dedicated cloud block volume to each sandbox decouples disk state from compute resources, but ties storage capacity management to individual volumes, with constraints on resizing and costs tied to provisioned capacity~\cite{aws-ebs-modify,gcp-resize-persistent-disk,aws-ebs-pricing,gcp-disk-pricing}.
Mounting a distributed file system inside each VM provides elastic storage capacity~\cite{aws-efs,juicefs}, but exposes guest file operations to remote metadata latency and contention~\cite{lv2022infinifs,aws-efs-performance,cephfs-best-practices}.
Neither abstraction alone addresses the broader problem of efficiently preserving, sharing, and restoring both disk and memory state across the sandbox lifecycle.

Our production workload characterization reveals two properties that enable a different approach: environment state evolves incrementally and is accessed sparsely.
Successive checkpoints share 99.58\% of stored rootfs bytes, and 76.1\% of non-zero guest memory remains unchanged across consecutive snapshots.
Meanwhile, unique reads cover only 0.12\% of logical disk capacity and 12.0\% of logical memory capacity at the median.
These properties suggest that the platform need not preserve each environment as an independent image or keep its entire state locally available for execution.

The key idea is to separate previously saved state from ongoing modifications and decouple state availability from whether it is stored locally.
Saved state can be represented as reusable immutable layers, while new modifications remain local for low-latency execution.
This organization allows a shared storage service to retain environment state independently of individual VMs.
However, fetching saved state on demand can expose startup and execution to remote-access latency, requiring mechanisms that minimize both unnecessary transfers and access stalls.

We present \textbf{\sysname{}}, an open-source, microVM-based sandbox platform that realizes state elasticity through a unified incremental representation of disk and memory state.

\sysname{} unifies base images and snapshots into immutable layers shared across environments, keeping ongoing modifications private and local (\S\ref{sec:design-layered-state}).
Preservation costs thus scale with modified state rather than environment size.
Separating local capture from remote publication also minimizes execution interruption during snapshotting (\S\ref{sec:design-snapshot}).

\sysname{} exposes layered disk and memory images without merging or downloading them upfront, combining on-demand fetching, startup working-set prefetching, background memory fetching, and foreground I/O prioritization to hide remote-access latency (\S\ref{sec:design-materialization}).

To accommodate fluctuating demand, \sysname{} reclaims physical memory as working sets shrink and enables higher-level platforms to release and restore entire VMs across longer idle intervals (\S\ref{sec:design-reclaim}).

We evaluate these mechanisms under real RL rollout workloads with replayed DeepSWE and Terminal-Bench trajectories.
Under a fixed 128~GiB memory budget, \sysname{} achieves $8.2\times$ and $42.0\times$ the peak rollout throughput of E2B and CubeSandbox, respectively, while matching Docker's peak throughput with microVM isolation.
These results show how state elasticity translates into system throughput.

\sysname{} is deployed at large scale at Moonshot AI, serving microVM sandboxes for agentic RL training and evaluation for Kimi K3 and K3.1~\cite{kimi2026k3}. The fleet averaged 6,700 sandbox creations per worker per day while supporting their training. \sysname{} has achieved sub-second sandbox startup and a memory overcommit ratio above 6$\times$ in production.

\section{Background and Motivation}
\label{sec:motivation}

\subsection{Agent Execution Environments}

An agent trajectory interleaves model inference with tool execution in a stateful environment~\cite{yao2022react,jimenez2024swebench}.
Agentic RL executes batches of such trajectories, referred to as rollouts, and uses task outcomes to update the policy~\cite{huang2026deepseek,kimi2026k3}.
Intermediate environment checkpoints enable failure recovery and branching from saved states~\cite{kimi2026k3,dong2026deltabox}.

Agent platforms host these environments in isolated sandboxes~\cite{huang2026deepseek,yan2026sandman,dong2026deltabox}, with isolation mechanisms ranging from processes and containers to microVMs and full VMs~\cite{huang2026deepseek,agache2020firecracker}.
In VM-based sandboxes, environment state comprises guest disk contents, memory, and vCPU and device state~\cite{firecracker-snapshot}. Together, these capture the guest execution context needed to resume a sandbox.
Platforms expose lifecycle operations to create, snapshot, pause, resume, and terminate sandboxes~\cite{e2b,cubesandbox}.
At cluster scale, platforms usually decouple compute from persistent state through shared remote storage~\cite{e2b,huang2026deepseek,cubesandbox}.

\subsection{Workload Analysis}
\label{sec:motivation-analysis}

To characterize the system-level demands of agent workloads, we analyze production traces from our Firecracker-based sandbox deployment at Moonshot AI.
The deployment supports large-scale agentic RL training and evaluation, serving tens of millions of rollouts across coding, terminal, and tool-use workloads on bare-metal worker nodes backed by remote object storage.
Worker nodes primarily have 192~CPUs, 768~GiB of memory, and 100~Gbps networking.
Individual sandboxes typically use 1--8~vCPUs, 4--16~GiB of memory, and 64--256~GiB virtual root disks, with medians of 2~vCPUs and 8~GiB of memory.
We combine 14-day fleet-wide lifecycle telemetry with stratified per-sandbox samples for state diffs, access patterns, and resource demand.

\subsubsection{Lifecycle Frequency and State Access}
\label{sec:motivation-lifecycle}

\begin{figure}[t]
  \centering
  \includegraphics[width=\columnwidth]{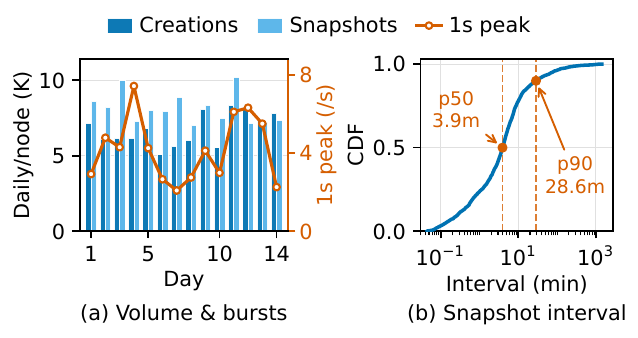}
  \caption{(a) Fleet-averaged per-node daily sandbox creations, snapshots, and 1-second creation burst peaks over 14 days. (b) CDF of inter-snapshot intervals across 1,975 consecutive snapshot pairs from 3,000 sampled sandboxes.}
  \label{fig:creation-snapshotting}
\end{figure}

\paragraph{Creation and Snapshotting.}
Batch-launched RL training and evaluation drive sustained lifecycle load and sharp bursts.
Over a 14-day production window, creations average 6.7K per node per day; fleet-averaged 1-second rates exceed 2.0/s per node daily and peak at 7.4/s (95$\times$ the mean; Figure~\ref{fig:creation-snapshotting}(a)).

Snapshots are even more frequent, averaging 8.1K per node per day (1.20$\times$ the creation rate) and peaking at 6.5/s per node (69$\times$ the mean).
In a daily-stratified sample of 3,000 completed sandboxes, 822 issue 2,797 explicit mid-rollout checkpoints to save progress or fork branches.
Among these sandboxes, snapshot counts have a median of 2, a p90 of 7, and a maximum of 53; 73.4\% capture multiple snapshots, accounting for 92.2\% of all captures.
Half of the inter-snapshot intervals are within 3.9~min and a quarter within 69~s (Figure~\ref{fig:creation-snapshotting}(b)).
Lifecycle operations are thus recurring costs within rollouts rather than one-time setup or teardown costs.

\begin{figure}[t]
  \centering
  \includegraphics[width=\columnwidth]{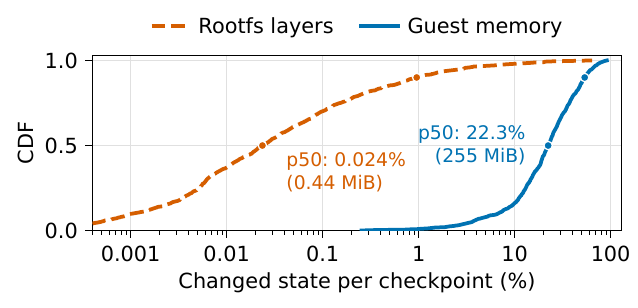}
  \caption{CDFs of incremental state changes across 1,200 consecutive snapshot pairs from distinct sandboxes.}
  \label{fig:checkpointing}
\end{figure}

\paragraph{Small State Changes.}
Despite this frequency, consecutive checkpoints change only a small fraction of the state they preserve.
We compare 1,200 adjacent snapshot pairs from distinct sandboxes in a time-stratified sample (Figure~\ref{fig:checkpointing}).
At 4~KiB page granularity, consecutive checkpoints modify 22.3\% of non-zero guest memory at the median and 53.7\% at the p90.
The median delta is 255~MiB out of 1.12~GiB of non-zero guest memory, representing 3.0\% of allocated memory.
Across all pairs, 76.1\% of non-zero guest memory remains unchanged; copying all non-zero guest pages would write 4.19$\times$ as many bytes as copying only changed pages.

Disk state is even more incremental.
The median checkpoint appends just 0.44~MiB, or 0.024\% of stored rootfs bytes (0.95\% at the p90).
Across all pairs, 99.58\% of stored rootfs bytes are shared; copying full stored images would write 239$\times$ as many bytes as copying only new layers.

\insight{Sandbox creation and checkpointing are frequent and bursty, yet successive snapshots share nearly all stored disk state and most non-zero guest memory.}
\label{ins:incremental-state}

\paragraph{Sparse State Access.}
Starting or resuming a sandbox touches only a small fraction of its disk state.
We measure 83,694 complete rootfs observation intervals, each running from startup or restore until deletion, the next snapshot, or the monitoring window limit.
Host-visible unique 4~KiB reads touch 183~MiB at the median and 526~MiB at the p90, covering 0.12\% and 0.74\% of logical disk capacity, respectively.
Read volume stays below 0.7~GiB at the p90 across all three interval endings: 515~MiB until deletion, 677~MiB until the next snapshot, and 688~MiB until the monitoring limit.

Guest memory access is noticeably denser than disk access but remains well below allocated capacity.
Across 33,183 complete memory intervals ending at deletion or the monitoring limit, unique 4~KiB reads cover 0.91~GiB (12.0\% of logical memory) at the median and 3.24~GiB (42.8\%) at p90.

\insight{Sandboxes access little of their state, with memory access substantially denser than disk access.}
\label{ins:sparse-access}

\begin{figure}[t]
    \centering
    \includegraphics[width=\columnwidth]{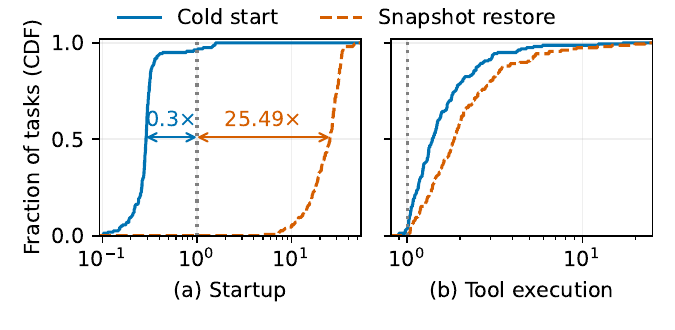}
    \caption{CDFs of sandbox startup and tool-execution slowdown under naive on-demand fetching relative to eager downloading, for cold starts and snapshot restores. Ratios below 1 indicate lower latency than eager downloading.}
    \label{fig:pull-strategy}
\end{figure}

\paragraph{Latency-Sensitive Startup and Execution.}
Fetching disk blocks and saved memory pages on demand avoids downloading the entire state before startup, but exposes sandbox startup and subsequent tool execution to remote access latency.
To quantify this trade-off, we replay Terminal-Bench and DeepSWE tool calls to compare on-demand fetching with eager downloading.
The compute-to-storage network emulates the 50~ms average object-storage RTT observed in production.
As shown in Figure~\ref{fig:pull-strategy}(a), naive on-demand fetching reduces cold-start latency to 0.29$\times$ and 0.35$\times$ that of eager downloading at the p50 and p90, respectively, reflecting the sparsity of disk reads.
In contrast, snapshot restoration suffers substantial startup slowdowns of 25.49$\times$ and 33.48$\times$ at the same percentiles.
This sharp reversal stems from remote accesses to the denser saved memory state on the startup critical path: across the replayed snapshot startups, on-demand fetching retrieves 7.25~GiB through 5.64 million source-read requests, with saved guest memory accounting for 98.7\% of these requests.
At least one vCPU is blocked in memory-file page-fault handling for a median of 99.62\% of the create window, indicating sustained memory-fault activity that exposes snapshot startup directly to remote access latency.
Beyond startup, naive on-demand access increases tool time by 1.39$\times$ and 2.71$\times$ for cold starts, and by 1.86$\times$ and 4.86$\times$ for snapshot restores, at the p50 and p90, respectively (Figure~\ref{fig:pull-strategy}(b)).

\insight{Naive on-demand fetching accelerates cold starts but incurs substantial remote-access stalls during snapshot restoration and tool execution.}
\label{ins:remote-latency}

\begin{motivationtakeaway}
\requirement{Fast stateful lifecycle operations and execution.}
\label{req:fast-lifecycle}
Starting, resuming, and snapshotting stateful sandboxes must remain fast under bursts and as state grows, with minimal execution interruption during snapshotting. Remote state access must minimize stalls during startup and execution.
\end{motivationtakeaway}

\subsubsection{Resource Demand Across Execution Phases}
\label{sec:motivation-efficiency}

\begin{figure}[t]
  \centering
  \includegraphics[width=\columnwidth]{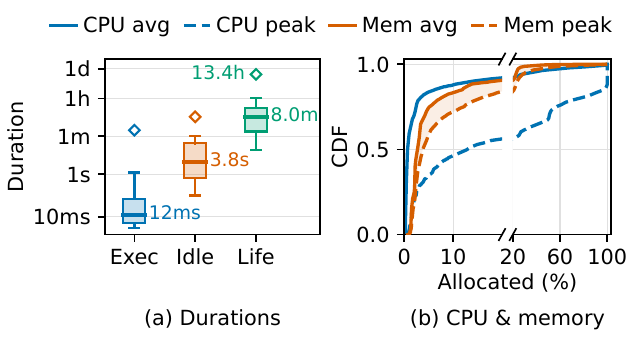}
  \caption{(a) Distributions of command execution duration, non-overlapping idle gaps between commands, and sandbox lifetime; boxes show p25--p75 with medians marked, whiskers show p10--p90, and diamonds show p99. (b) Fleet-weighted per-sandbox CDFs of mean and peak CPU and active guest memory utilization across 7,904 sandboxes on 80 nodes; the broken x-axis expands 0--20\%.}
  \label{fig:stranded-capacity}
\end{figure}

\paragraph{Long Lifetimes and Idle Gaps.}
Sandbox lifetimes are long and heavily skewed (Figure~\ref{fig:stranded-capacity}(a)).
Across 53,151 stratified completed sandboxes, half run longer than 8.0~min and 10\% exceed 63.7~min.
The longest-lived 1\% exceed 13.4~h and account for 45.6\% of all sandbox-hours.

Despite these long lifetimes, live sandboxes spend most of their time waiting for model inference, scoring, or scheduling between tool calls.
Guest commands last 12~ms at the median, dominated by lightweight file and shell operations, whereas non-overlapping idle gaps between commands last 3.8~s at the median (308$\times$).
Idle time is also heavily concentrated in long intervals: gaps of at least one minute account for just 10.6\% of gap occurrences yet contribute 83.8\% of the observed time between commands.
Active execution consequently accounts for only 1.1\% of wall-clock lifetime at the median and 8.0\% in aggregate.

\paragraph{Demand Tracks Execution Phases.}
Compounding these idle gaps, resource demand swings sharply across execution phases (Figure~\ref{fig:stranded-capacity}(b)).
We examine a fleet-weighted 1~s trace of 7,904 sandboxes across 80 nodes totaling 17,492 sandbox-hours.
Per-sandbox CPU utilization stays near idle on average with a 0.7\% median, yet peaks saturate 100\% of allocated cores at the p90.
The resulting CPU peak-to-mean ratio reaches 8.2$\times$ at the median and 53.3$\times$ at the p90.
Active guest memory excluding page cache averages just 2.7\% of allocated memory at the median, yet reaches peak-to-mean ratios of 4.4$\times$ at the p90 and 10.2$\times$ at the p99.
Sizing statically to average demand starves intensive build and test phases, whereas sizing to peaks leaves 81.0\% of sandbox-hours below 5\% CPU and 20\% active memory.

Crucially, these resource peaks are transient.
We identify a memory burst whenever a sandbox's 1-minute peak active memory reaches a local maximum at least 2$\times$ and 256~MiB above its prior 3-minute median.
Within 10~minutes of such a peak, active memory falls by at least half in 81.9\% of bursts, with a median drop of 70.7\%.
Unlike vCPUs, which the host scheduler multiplexes across idle periods, a decline in active guest memory does not automatically release host memory: page cache accounts for 55.4\% of guest-occupied memory, and pages freed by the guest can remain mapped in the VMM.

\insight{Sandboxes spend most of their lifetimes between commands and experience transient resource peaks, yet idle memory can remain resident on the host.}
\label{ins:variable-demand}

\begin{motivationtakeaway}
\requirement{High-density sandbox hosting.}
\label{req:resource-efficiency}
Large numbers of concurrent and intermittently active sandboxes should run with a low per-sandbox physical resource footprint, enabling higher sandbox density and lower infrastructure cost per rollout.
\end{motivationtakeaway}

\section{Design Overview}
\label{sec:design-overview}

\sysname{} realizes state elasticity by letting changes determine what to preserve, accesses determine what to fetch, and execution activity determine which resources to retain.

\begin{figure*}[ht]
    \centering
    \includegraphics[width=0.75\textwidth]{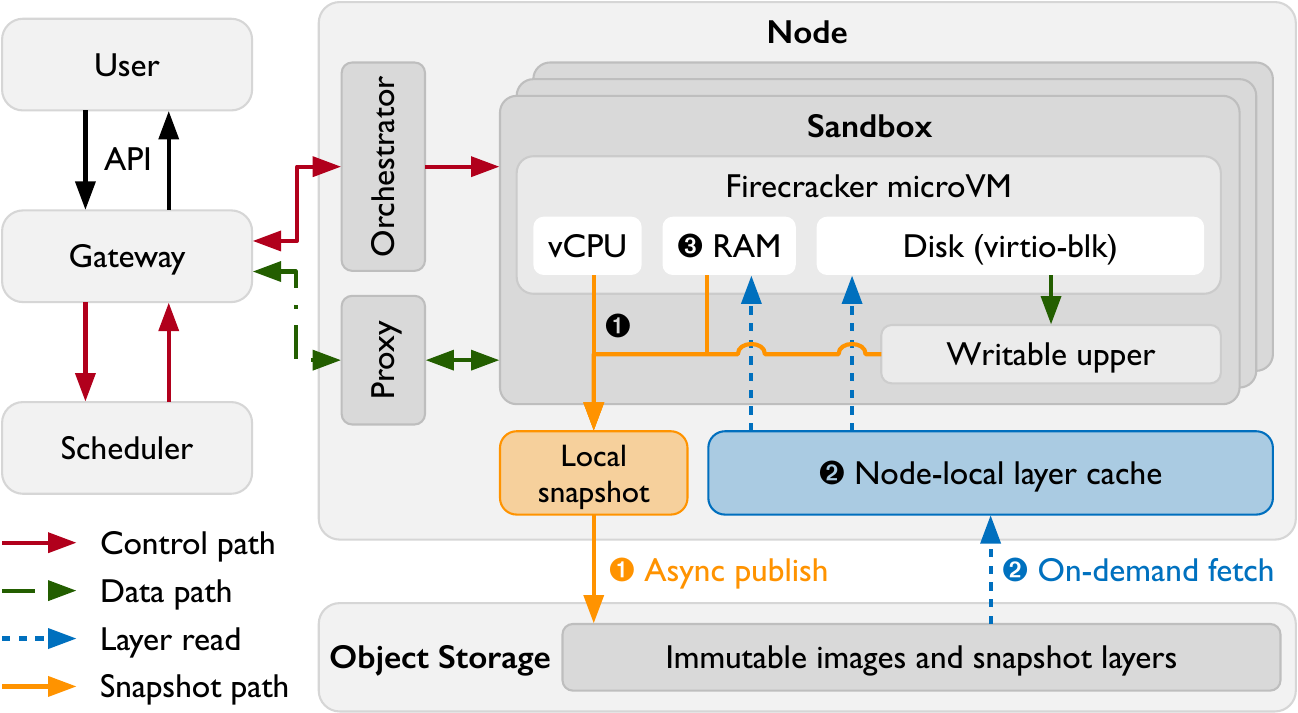}
    \caption{\sysname{} architecture. Callouts mark state preservation, on-demand access, and resource reclamation.}
    \label{fig:design-overview}
\end{figure*}

Figure~\ref{fig:design-overview} shows the architecture.
The gateway routes user requests, consulting the scheduler for sandbox placement.
Each node runs an orchestrator that manages Firecracker microVM sandboxes~\cite{agache2020firecracker} and a proxy that forwards data-plane requests.

Disk and memory state are represented using a unified layered architecture.
Each sandbox maintains a private writable upper for disk modifications and accesses inherited disk and memory state through immutable layers (\S\ref{sec:design-layered-state}).
Snapshotting captures VM context, dirty memory pages, and disk modifications locally, allowing the same VM to resume execution before asynchronous publication to object storage (\circled{1}; \S\ref{sec:design-snapshot}).

Immutable layers are cached and shared across sandboxes on each node, with missing data fetched on demand, allowing sandboxes to start before all their state is available locally.
Prefetching, background fetching, and foreground I/O prioritization reduce stalls during startup and execution (\circled{2}; \S\ref{sec:design-materialization}).

\sysname{} further reclaims free and cold guest memory during execution and enables higher-level platforms to pause sandboxes during prolonged inactivity, freeing capacity for other rollouts (\circled{3}; \S\ref{sec:design-reclaim}).

Parts of \sysname{}'s storage architecture and implementation have also been adopted by DSec~\cite{huang2026deepseek}, a production sandbox platform for large-scale agentic training.
We discuss the relationship between the two systems in \S\ref{sec:related-work}.

\section{Efficient State Preservation}
\label{sec:design-preservation}

Frequent stateful operations require reducing the amount of state preserved and limiting execution disruption.
\sysname{} combines incremental layered state with low-interruption snapshotting to address these complementary costs.

\subsection{Incremental Layered State}
\label{sec:design-layered-state}

Successive snapshots share most of their disk and memory state (Insight~\ref{ins:incremental-state}).
To avoid repeatedly preserving unchanged state, \sysname{} separates reusable saved state from private modifications using three types of objects:

\begin{itemize}
    \item \textit{Immutable layers} store base images and sealed disk or memory deltas that successive environments can reference. Multiple layers stack by logical position and jointly define the saved state visible to an environment.
    \item \textit{Private writable uppers} hold node-local modifications not yet incorporated into immutable layers.
    \item A \textit{snapshot record} references the disk and memory layers and VM context needed to restore an environment.
\end{itemize}

\paragraph{State Placement and Publication.}
Committed state must outlive individual VMs and remain accessible across the cluster, whereas mutable state requires low-latency writes.
The immutable layered representation naturally fits object storage, which provides shared, scalable capacity without requiring a dedicated volume for each environment.
\sysname{} therefore stores immutable layers and snapshot records in object storage while keeping disk writes in a local upper and memory modifications in the VMM.
At snapshot time, \sysname{} captures dirty memory pages, seals the uppers, and asynchronously publishes the resulting layers and snapshot record (\S\ref{sec:design-snapshot}).
This design reconciles mutable execution with immutable object storage while making preservation costs scale with changed state rather than provisioned capacity.

\paragraph{Sharing Immutable Layers.}
Maintaining reference counts along shared layer histories would make snapshot forks increasingly expensive and create contention on common ancestors.
\sysname{} exploits the immutability of sealed layers: once sealed, a layer's dependency on its predecessor remains unchanged as new branches inherit it.
Layers are stored by their SHA-256 digests to deduplicate identical content, while predecessor links form a forest of shared histories.
Each snapshot, volume, or image retains ownership references only to its chain heads, avoiding reference-count updates along shared prefixes when new branches are created.

\paragraph{Concurrent State Reclamation.}
Deleting a snapshot must preserve both shared dependencies and ongoing accesses.
\sysname{} therefore separates logical deletion from physical reclamation: retiring a snapshot prevents new accesses (\emph{pins}) while preserving existing ones.
Once all pins are released, the collector removes its head references and recursively reclaims unreferenced layers from leaves toward roots, stopping at shared prefixes.

Concurrent snapshot publication complicates reclamation: a new branch may reference a layer being reclaimed.
\sysname{} coordinates publishers and the collector through ordered database locks, atomically rechecking dependencies and marking eligible layers as \emph{deleting} to prevent new references.
Physical deletion then proceeds independently and can be retried after failures.
Finally, the underlying object is removed only if no other live references its content digest.

\paragraph{Bounding Write Amplification.}
An append-only upper packs writes sequentially, even when they target distant guest blocks.
Repeated writes to the same block leave multiple versions in the upper, although the next snapshot needs only the latest.
A sparse upper handles overwrites in place by storing each block at its guest-disk offset.
Holes consume no data blocks on the host filesystem, but writes to distant guest blocks remain far apart in the file.
Publishing those writes as a compact object requires gathering the written extents.

\sysname{} combines sequential placement for new data with in-place updates for overwrites.
On the first write to a logical range, it appends the data to the private disk upper and records the mapping from guest offset to upper offset in an extent index.
Subsequent writes to that range update the mapped extent in place.
This packs data from scattered guest writes together and lets repeated overwrites reuse the same space.
At snapshot time, \sysname{} appends the final extent index to the data and seals the upper as an immutable layer.

\subsection{Low-Interruption Snapshotting}
\label{sec:design-snapshot}

The layered representation in \S\ref{sec:design-layered-state} reduces the amount of state captured at each snapshot.
However, taking a snapshot mid-rollout can still disrupt running tools and their client connections.
For example, E2B terminates the source VM and launches a replacement from the snapshot, requiring the client to reconnect~\cite{e2b-snapshot}.
\sysname{} instead implements \textit{snapshot-and-continue}, separating local state capture from remote publication and resuming execution on the original VM immediately after local capture.
The snapshot proceeds in three steps.

\paragraph{Capture VM State and Memory.}
\sysname{} pauses the VM and instructs Firecracker to save the vCPU and device state.
Firecracker's standard differential snapshot writes dirty memory pages to an intermediate file, which \sysname{} would then need to read back to construct a memory layer.
We extend Firecracker to report the host address, length, and memory-image offset of each dirty range.
\sysname{} reads these ranges directly from the paused Firecracker process using \texttt{process\_vm\_readv}~\cite{linux-process-vm-readv} and writes them into an immutable memory layer.
This eliminates the intermediate memory-image I/O from the execution-critical path.

\begin{figure}[t]
    \centering
    \includegraphics[width=\columnwidth]{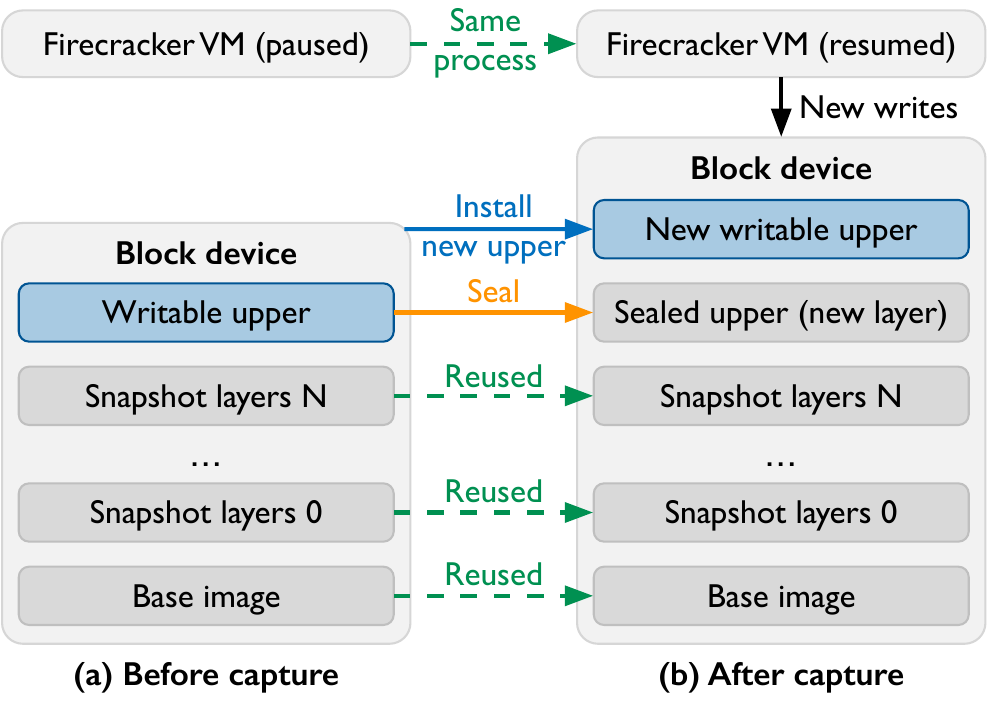}
    \caption{Disk-layer transition during snapshot capture.}
    \label{fig:snapshot-disk}
\end{figure}

\paragraph{Seal and Switch the Disk Upper.}
Unlike memory modifications, disk writes have already accumulated in the private writable upper during execution.
As illustrated in Figure~\ref{fig:snapshot-disk}, the storage backend acquires an exclusive lock on the disk image, seals the current upper as a new immutable layer, and installs a fresh writable upper on the same logical block device.
The lock serializes this transition with in-flight writes, while previously inherited layers remain unchanged.
This preserves the captured disk state while directing subsequent guest writes to the new upper, without replacing the VM or its block device.

\paragraph{Resume Execution and Publish the Snapshot.}
With the VM state and layers captured locally, \sysname{} resumes the original Firecracker process, preserving running tools and their connections.
While the VM continues executing, \sysname{} compresses the sealed disk and memory layers using LZ4 or Zstd, computes their SHA-256 digests, and uploads the resulting artifacts to object storage.
Once all artifacts are available, \sysname{} commits the snapshot record, making the snapshot available for restore on other nodes.

\section{Fast State Loading and Execution}
\label{sec:design-materialization}

A sandbox restored from a snapshot needs access to its saved disk and
memory, although it may touch only a fraction of either image
(Insight~\ref{ins:sparse-access}). \sysname{} makes both images accessible
on demand, using prefetching and background transfers to reduce time that execution spends waiting for remote data.

\subsection{Exposing Layered State to VMs}
\label{sec:design-materialization-views}

A VM requires a writable disk with a contiguous logical address space,
and its VMM must be able to fault in saved memory at page granularity.
Eagerly downloading and assembling the snapshot layers would put the
transfer of both images on the restore path.

\paragraph{On-Demand Layer Access.}
\sysname{} uses OverlayBD~\cite{li2020dadi,overlaybd} to present an ordered stack of
layers as a logical block image. Its index resolves each logical range to
the newest layer that covers it. The disk image combines inherited layers
with the sandbox's private writable upper. A separate image combines the
saved memory layers and exposes their contents at the offsets expected by
the VMM. \sysname{} also converts user-supplied OCI base images into
OverlayBD layers so that they use the same disk read path.

\paragraph{Node-Local Layer Cache.}
\sysname{} caches immutable layers on each node for reuse across sandboxes.
Remote layers are cached at block granularity.
Under capacity pressure, \sysname{} first evicts layers unused by running sandboxes in LRU order, then reclaims blocks from idle layers backing running sandboxes, refilling them on access.
Converted OCI images are cached by manifest digest, with concurrent conversions coalesced and common layers shared across images.
Since these layers cannot be refetched directly, \sysname{} tracks image and sandbox references, evicts images in LRU order, and deletes only unreferenced layers.

\paragraph{Low-Overhead Block Device Interface.}
TCMU~\cite{linux-tcmu} introduces a SCSI target path, NBD~\cite{nbd} carries block requests
over a socket, and FUSE and virtio-fs expose filesystem interfaces~\cite{linux-virtiofs}.
Since OverlayBD already resolves reads and writes at block granularity,
\sysname{} exposes its disk and memory images through Linux ublk~\cite{linux-ublk}.
The ublk driver forwards requests from blk-mq queues to the userspace
OverlayBD backend through io\_uring.

A private writable ublk device backs each sandbox disk. For memory,
Firecracker maps a read-only ublk device copy-on-write. Sandboxes
restored from the same snapshot on a node can therefore share the device
and its host page cache while keeping guest writes private. When a memory
access misses in that page cache, the read reaches OverlayBD. If the
corresponding object block is also absent from the node's storage cache,
the fault must wait for a remote read.

\subsection{Hiding Remote Access Latency}
\label{sec:design-materialization-prefetch}

On-demand fetching works well for sparse disk accesses, but a vCPU that
faults on a snapshot page must wait for a remote read if the backing data
is absent from the node's cache (Insight~\ref{ins:remote-latency}).
Following the record-and-prefetch approach used for serverless snapshots~\cite{ustiugov2021benchmarking,ao2022faasnap},
\sysname{} uses a startup profile recorded from the same snapshot to
prefetch memory ranges likely to be needed first during restore.
As the sandbox runs, \sysname{} fetches additional memory-layer blocks in
the background while giving foreground reads priority.

\subsubsection{Profiling and Prefetching the Startup Working Set}

After snapshot capture, \sysname{} launches a short-lived recording VM from the resulting snapshot while its layers are being published.
The recording VM uses a dedicated read-only memory device to prevent reads by other VMs from obscuring the recorded access pattern.

\sysname{} arms the recorder before Firecracker loads the snapshot so that
it observes both load-time reads and early guest faults. At request
submission, the recorder identifies the 4\,KiB logical pages covered by
each memory-device read. A bitmap suppresses duplicate entries, and an
ordered trace records when each page is first requested. \sysname{} merges
adjacent pages into ranges, orders them by first read, and saves them
as the snapshot's startup manifest.

On a subsequent restore, \sysname{} uses the manifest to issue reads ahead
of the VM. For a locally stored snapshot, it issues buffered reads
through the same shared memory device that Firecracker maps, warming the
host page cache that serves subsequent faults. For a snapshot in object
storage, the recorded logical offsets must first be mapped to byte ranges
in the published layer objects. \sysname{} uses the OverlayBD layer index
and, for compressed layers, the ZFile~\cite{li2020dadi} block index to
identify the required object blocks. It fetches missing blocks in
parallel into the node's storage cache. Restore proceeds alongside
prefetch, and pages the VM reaches first use the normal demand-read path.

\subsubsection{Combining Foreground On-Demand Reads with Background Batch Fetching}

The startup manifest covers the observed restore path. Once a tool begins
executing, it can touch memory outside those ranges, and successive
cache misses can each expose a remote round trip. \sysname{} therefore
pairs foreground on-demand reads with background downloads of the remaining
memory layers.

\paragraph{Choosing the Transfer Granularity.}
A foreground miss fetches a 256\,KiB cache block, limiting the amount of
data a fault must wait for. The background downloader works in 16\,MiB
chunks to amortize request overhead. Within a chunk, it skips blocks
already cached and combines adjacent missing blocks into a single remote
range read. Foreground reads, startup prefetches, and bulk downloads
coordinate fills at cache-block granularity. A background-fetched block can thus serve a later fault without
another object request.

\paragraph{Handling Bandwidth Contention.}
During concurrent restores, one sandbox's bulk download can occupy the
storage link just as another sandbox faults. Foreground demand reads
bypass background admission, and startup prefetches receive priority over
bulk downloads. The node tracks outstanding foreground reads, remote read
latency, and congestion signals such as throttling and timeouts. It
reduces background concurrency as foreground requests accumulate or
latency rises above its recent baseline, and increases concurrency as the
remote source recovers. Limits on concurrent layer files, chunks per
layer, and total in-flight chunks bound the amount of background work
admitted at once.

\section{Scaling Through Resource Reclamation}
\label{sec:design-reclaim}

Releasing resources as demand falls saves capacity, but introduces reclamation and restoration work. This transition must remain cheap enough to benefit short workload phases (Insight~\ref{ins:variable-demand}). \sysname{} addresses this trade-off at two granularities: automatically reclaiming cold and free memory within running VMs, and enabling higher-level platforms to release entire VMs while retaining their execution state.

\subsection{Working-Set-Aware Memory Reclamation}

As working sets shrink, idle pages should stop consuming host memory without disrupting execution.
Conventional virtio-balloon inflation reduces memory available to the guest and can induce guest memory pressure~\cite{waldspurger2002memory,firecracker-ballooning}.
Small targets can leave cold pages resident; aggressive targets risk guest OOM~\cite{firecracker-ballooning}.
Memory hot-unplug operates at memory-block granularity and requires offlining, which can involve page migration or fail when pages cannot be moved~\cite{linux-memory-hotplug}.
We therefore use page-level reclamation for short workload phases.

\sysname{} uses DAMON\_RECLAIM~\cite{linux-damon-reclaim} to reclaim cold file-backed pages and virtio-balloon free-page reporting~\cite{linux-free-page-reporting} to return both newly reclaimed and previously freed pages to the host.
Physical memory consumption thus follows the shrinking working set without reducing guest-visible memory, restarting the VM, or committing locally modified state.

\subsection{Releasing Execution Resources Through Lightweight Pause and Resume}

For longer idle intervals, such as scheduling gaps, \sysname{} enables higher-level platforms to release entire VMs while preserving their execution state.

\sysname{} reuses the incremental state-capture path (\S\ref{sec:design-snapshot}) but makes it even lighter by omitting layer sealing and snapshot upload, retaining the writable upper locally while releasing the VM.
On resume, \sysname{} restores the VM on the same node from previously saved state and retained local modifications, loading disk and memory state on demand (\S\ref{sec:design-materialization}).

Pause and resume costs thus scale with state changes and subsequent state accesses, respectively, enabling higher-level platforms to efficiently release resources during inactive phases while preserving trajectory continuity.

\section{Implementation}
\label{sec:implementation}

\sysname{}'s implementation is primarily Rust, with the gateway and the scheduler written in Go, and contains approximately 133\,K lines of production code.
The Firecracker fork adds approximately 1.7\,K lines of Rust code spanning the API server, the VMM's guest-memory and snapshot paths, and virtio-block I/O, adding guest-memory-region and dirty-memory-range reporting, state-only snapshots, selective KVM pre-faulting, and direct I/O for backing files.
The source code is available at \url{https://github.com/kvcache-ai/AgentENV} and \url{https://github.com/kvcache-ai/firecracker}.

\paragraph{Placing Sandboxes Across Nodes.}
The scheduler excludes unavailable or overloaded nodes and filters the remaining candidates according to hardware requirements, such as CPU vendor and architecture.
It then distributes sandbox creation requests across eligible nodes in round-robin order.

\paragraph{Amortizing Storage Service Overhead.}
Creating the storage and remote-download machinery separately for each sandbox duplicates ublk queue workers and remote-I/O runtimes.
\sysname{} instead places all ublk devices on a node in one daemon and drives their request queues with io\_uring workers.
It uses a dedicated remote-I/O runtime for object-storage and registry reads, independent of any individual device, and coalesces concurrent requests for the same artifact.
This design amortizes storage-service overhead across sandboxes and avoids duplicate downloads.

\paragraph{Preserving Network Isolation Across Restores.}
Restoring multiple sandboxes from the same snapshot replicates their guest network configuration.
To avoid address conflicts without reconfiguring the guest, \sysname{} assigns each sandbox a dedicated Linux network namespace containing a TAP device and connects it to the host through a veth pair.
All sandboxes use the same guest IP address, which namespace-local NAT rules map to a distinct host-visible address.
On restore, \sysname{} binds the saved virtual network interface to the target namespace's TAP device.

\paragraph{Prewarming Lifecycle Resources.}
Resuming a sandbox requires creating a Firecracker process, allocating a network namespace, and preparing a ublk device before the VM can run, which incurs non-trivial latency especially under high-concurrency deployments.
\sysname{} pre-creates these resources in two warm pools: the Firecracker pool keeps processes together with their network infrastructure, and the block-device pool keeps reusable ublk devices.
When creation requests arrive, these pools provide a fast path.

\section{Evaluation}
\label{sec:evaluation}

We evaluate \sysname{}'s ability to deliver fast stateful lifecycle operations and execution, as well as high-density sandbox hosting, through end-to-end rollout experiments and targeted microbenchmarks.

\subsection{Setup}

\paragraph{Testbed.}
We use two identical servers connected by a 10~Gbps network, each with two Intel Xeon Gold 6240R CPUs (24 cores and 48 threads each), 384~GiB of DRAM, and NVMe-backed XFS storage, running Ubuntu 26.04 with Linux 7.0.
One hosts the control plane, container registry, and MinIO~\cite{minio} object store; the other hosts all sandboxes.
We inject a 50~ms RTT between the worker and the storage service to emulate realistic object storage access latency.

\paragraph{Baselines.}
We compare \sysname{} with two representative self-hosted microVM platforms: E2B (2026.30)~\cite{e2b} and CubeSandbox (Cube, v0.7.2)~\cite{cubesandbox}.
E2B uses Firecracker with an NBD-backed userspace block device and restores memory by copying snapshot pages into the VM address space via userfaultfd~\cite{userfaultfd}.
Cube uses Cloud Hypervisor~\cite{cloudhypervisor} as its VMM and provides a distributed block-volume abstraction backed by object storage through its CubeS3lvol.

\paragraph{Preparation.}
We synchronize and drop host page caches before each platform session and use fresh work directories for cold-cache experiments.
Unless otherwise specified, the microbenchmarks use sandboxes with 2~vCPUs, 4~GiB of RAM, and a 64~GiB root disk.
To approximate production compressibility, we fill each synthetic 4~KiB page with random bytes (65\% for disk and 20\% for memory) and a repeated nonzero byte for the remainder.
For Cube, we wait for ext4 inode-table initialization to complete before capturing initial snapshots, avoiding background writes that inflate snapshot latency and storage footprint.

\subsection{End-to-End State Elasticity}
\label{sec:eval-end-to-end}

We evaluate the end-to-end benefits of state elasticity using real agentic-RL workloads from DeepSWE~v1.1~\cite{datacurve2026deepswev11} and Terminal-Bench~4.0~\cite{merrill2026terminal}.
In addition to microVM platforms, we include Docker~\cite{docker} as a container baseline, using image commits and registry pushes for filesystem checkpointing.

\paragraph{Workloads.}
We replay the official GLM-5.3 trajectories~\cite{datacurve2026deepsweglm53traces,terminalbench2026glm53traces}, preserving model decisions and inter-step timing, including model-wait intervals.
We exclude tasks with invalid traces, GPU or multi-container requirements to ensure reproducible, comparable execution across platforms.
Each platform uses native images and snapshots prepared according to the task specifications.
For each eligible task, we sample four trajectories with replacement from its valid traces using a fixed seed.
We shuffle these four-trajectory task groups and use the same dispatch order across platforms.
To emulate frequent checkpointing in RL training, we capture a snapshot every 20 trajectory steps.
All platforms use the official task verifiers to validate completed trajectories.

\paragraph{Methodology.}
We vary rollout concurrency under a memory budget of 128~GiB covering sandboxes and platform services.
Each rollout occupies a concurrency slot from sandbox creation through replay, verification, and cleanup.
Over a three-hour window from the first dispatch, we count rollouts upon verifier completion and tool calls upon return.

\begin{figure}[t]
    \centering
    \includegraphics[width=\columnwidth]{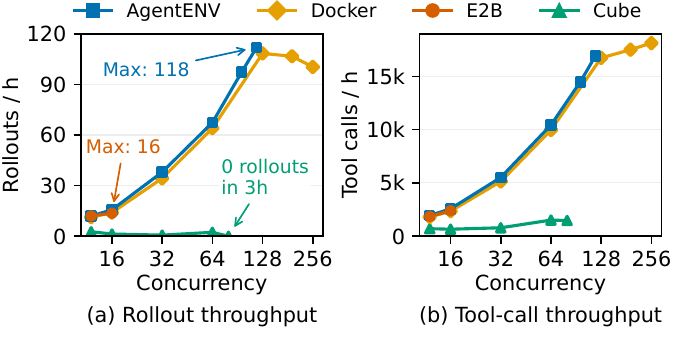}
    \caption{Rollout and tool-call throughput under a 128~GiB memory budget. Max labels mark concurrency limits.}
    \label{fig:rollout-throughput}
\end{figure}

\paragraph{End-to-End Throughput.}
Figure~\ref{fig:rollout-throughput} shows that \sysname{} achieves a peak throughput of 112 rollouts/h, outperforming E2B and Cube by $8.2\times$ and $42.0\times$, respectively.
Despite providing microVM isolation, \sysname{} exceeds Docker's peak rollout throughput by 3.4\% and its rollout and tool-call throughput at concurrency 64 by 5.2\% and 4.7\%, respectively.

\paragraph{Lifecycle Efficiency.}
With on-demand access to layered state, \sysname{}'s median startup latency increases only from 0.59 to 1.90~s as concurrency grows from 16 to 118.
In contrast, Docker's median startup latency increases from 3.22~s at concurrency 16 to 114.4~s at 256 due to image pulling and extraction, while Cube's eager image downloading results in a p95 of 223~s at concurrency 80.

\sysname{}'s incremental snapshot-and-continue path keeps median snapshot latency within 1.33--1.42~s, compared with E2B's 13.4~s even at concurrency 16.
Cube completes no rollout at concurrency 80, with a median successful snapshot latency of 275~s.
Increasing Docker's concurrency from 128 to 256 raises its median snapshot latency from 30.9 to 182.3~s and reduces rollout throughput from 108.3 to 100.3 rollouts/h despite increasing tool-call throughput.
Longer startup and snapshot delays thus limit concurrency gains.

\paragraph{Remote Storage Efficiency.}
At concurrency 16, \sysname{} transfers 3.33~GiB per completed rollout, compared with 22.90~GiB for E2B and 68.88~GiB for Cube, approaching Docker's 3.15~GiB while preserving full VM state.
Incremental preservation and on-demand retrieval cut \sysname{}'s per-checkpoint uploads by over 81\% and total downloads by over 92\% versus both microVM baselines.

\paragraph{High-density Sandbox Hosting.}
By sharing immutable snapshot state through copy-on-write and reclaiming memory as resource demand subsides, \sysname{} supports substantially higher sandbox density.
Under the same memory budget, \sysname{} sustains 118 concurrent rollouts, $7.4\times$ as many as E2B.
The resulting memory overcommit ratio reaches $7.13\times$ at peak and a time-weighted mean of $6.76\times$, compared with E2B's $1.00\times$ and $0.92\times$.

The following microbenchmarks isolate the contributions of efficient state preservation (\S\ref{sec:eval-preservation}), state access during snapshot restore and execution (\S\ref{sec:eval-materialization}), layered I/O performance (\S\ref{sec:eval-io}), and memory reclamation (\S\ref{sec:eval-memory-reclamation}).

\subsection{State Preservation}
\label{sec:eval-preservation}

\begin{figure}[t]
    \centering
    \includegraphics[width=\columnwidth]{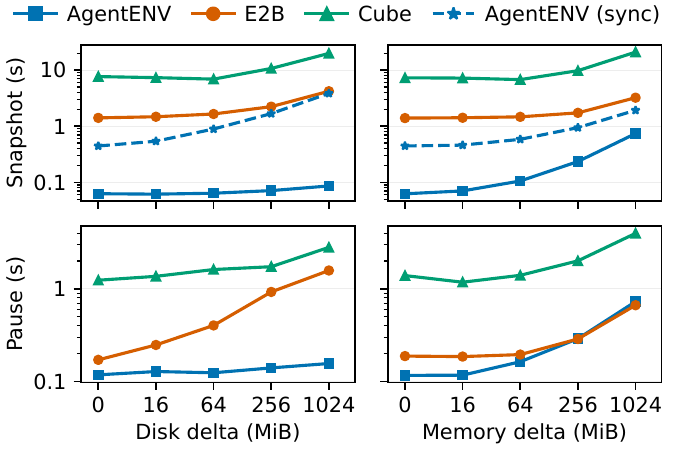}
    \caption{Snapshot (top) and pause (bottom) latency versus disk (left) and memory (right) changes. \sysname{} (sync) waits for publication.}
    \label{fig:preservation-delta}
\end{figure}

We examine how much work state preservation places on the execution path and how that work changes with the amount and location of modified state.

\paragraph{Methodology.}
Each trial restores a prepared native snapshot, applies a controlled disk or memory delta, and invokes snapshot or pause.
Disk writes use direct I/O followed by \texttt{fsync}; memory writes modify anonymous pages held by a resident C process.
For \sysname{}, snapshot API latency measures local capture, while \sysname{} (sync) additionally waits for remote publication.

\paragraph{Snapshot and Pause Latency.}
Figure~\ref{fig:preservation-delta} shows the snapshot and pause latencies for disk and memory changes from 0 to 1~GiB.
\sysname{}'s API latency increases only from 63 to 86~ms for disk and from 63 to 740~ms for memory.
The different sensitivity to disk and memory changes reflects their distinct capture costs.
Disk changes are tracked during execution, requiring only a layer switch, whereas modified memory must be copied from the VMM at capture time (\S\ref{sec:design-snapshot}).
By resuming execution before publication, \sysname{} removes persistence costs from the critical path: waiting for publication increases its latency to 3.84~s and 1.92~s for 1~GiB disk and memory deltas, respectively.

In contrast, the baselines keep costly persistence operations within the snapshot API call.
E2B's API latency grows from 1.41 to 4.20~s for disk and from 1.40 to 3.22~s for memory, with measured upload times of 2.15~s for a 1~GiB disk delta and 1.73~s for a memory delta.
Cube's particularly high latency stems from volume export, whose duration increases from 3.0 to 15.0~s as disk changes grow.

\begin{figure}[t]
    \centering
    \includegraphics[width=\columnwidth]{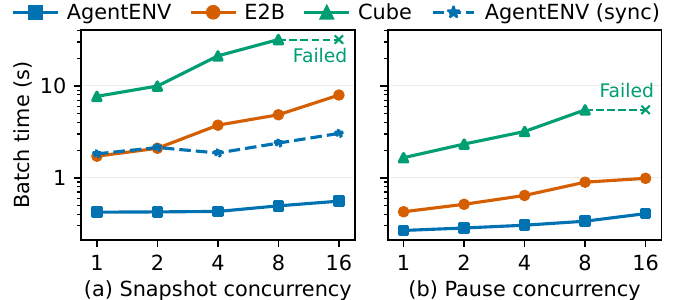}
    \caption{Batch completion time for concurrent snapshot (a) and pause (b). \sysname{} (sync) waits for publication. Cube fails to complete either operation at concurrency 16.}
    \label{fig:preservation-concurrency}
\end{figure}

\paragraph{Concurrent Snapshot and Pause.}
We concurrently invoke snapshot or pause on 1--16 sandboxes, each with 64~MiB of changes to both disk and memory, measuring batch time from the first API invocation to the last return.
As concurrency increases, \sysname{}'s batch completion time grows only from 423 to 557~ms for snapshot and from 267 to 408~ms for pause, outperforming E2B by up to $14.3\times$ and $2.7\times$ (Figure~\ref{fig:preservation-concurrency}).
Even including publication, \sysname{} achieves a $2.6\times$ snapshot speedup at concurrency 16.

E2B's synchronous upload limits scalability, with per-sandbox upload time increasing from 0.83 to 4.96~s and batch traffic reaching 4.51~GiB, compared with \sysname{}'s 1.01~GiB.
Cube's batch completion time increases from 7.709 to 31.992~s for snapshot and from 1.656 to 5.493~s for pause as concurrency increases from 1 to 8.
Its concurrent snapshot exports contend for a shared volume-store drain, resulting in export timeouts at concurrency 16, where pause also fails due to an internal locking panic.

\paragraph{Overwrite Behavior.}
\sysname{}'s hybrid write path bounds space amplification: overwriting a 64~MiB region 16 times with incompressible data consumes only 128.0~MiB, compared with 1,026.0~MiB for a log-structured upper.

\paragraph{Connection Interruption during Snapshots.}
We trigger a snapshot with 64~MiB of disk and memory changes while streaming 1~KiB responses every 10~ms.
Table~\ref{tab:preservation-continuity} shows that \sysname{} preserves the original connection with a maximum response gap of 121~ms, despite a snapshot API latency of 451~ms.
In contrast, E2B replaces the original VM, while Cube loses its data-plane connection during suspension; both require reconnection.
By resuming the original VM immediately after incremental capture, \sysname{} preserves live connections while publishing state asynchronously.

\begin{table}[t]
    \centering
    \caption{Connection interruption during snapshotting with 64~MiB of disk and memory changes. \textit{No-op} denotes execution without snapshotting. Latencies and gaps are in ms.}
    \label{tab:preservation-continuity}
    \setlength{\tabcolsep}{4pt}
    \begin{tabular}{@{}lrrrr@{}}
        \toprule
        \multirow{2}{*}[-2pt]{Platform} & \multirow{2}{*}[-3pt]{\shortstack{Snapshot\\API latency}} & \multicolumn{2}{c}{Max. response gap} & \multirow{2}{*}[-2pt]{Reconnects} \\
        \cmidrule(lr){3-4}
         & & No-op & Snapshot & \\
        \midrule
        \sysname{} & 451    & 10 & 121   & 0 \\
        E2B      & 1,717  & 10 & 1,621 & 1 \\
        Cube     & 10,010 & 12 & 2,935 & 1 \\
        \bottomrule
    \end{tabular}
\end{table}

\subsection{Snapshot Restore and Execution}
\label{sec:eval-materialization}

We evaluate on-demand state transfer and latency hiding during restoration and execution from remote snapshots, followed by concurrent startup from local state.

\paragraph{Methodology.}
We concurrently restore 1--16 sandboxes from distinct snapshots containing independently seeded 1~GiB files or resident anonymous allocations.
All sandboxes share a 1~Gbps storage link with 50~ms RTT, exposing bandwidth contention as concurrency increases.
After restore, one thread per sandbox randomly accesses 1\% of the file through 256~KiB direct I/O or 10\% of the allocation through 4~KiB page accesses.
Batch time spans simultaneous restore initiation through completion of all access commands.

\begin{figure}[t]
    \centering
    \includegraphics[width=\columnwidth]{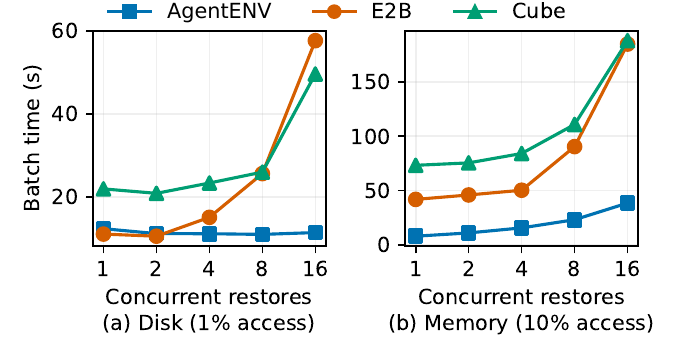}
    \caption{Concurrent restores and execution to (a) 1\% of a 1~GiB file or (b) 10\% of a 1~GiB memory allocation, over a shared 1~Gbps link with 50~ms RTT.}
    \label{fig:materialization-concurrent}
\end{figure}

\paragraph{Remote Disk Access.}
Figure~\ref{fig:materialization-concurrent}(a) shows that \sysname{} maintains batch completion times within 11.00--12.37~s as concurrency increases from 1 to 16, outperforming E2B and Cube by $5.04\times$ and $4.34\times$ at concurrency 16.
By fetching compressed 256~KiB cache blocks, \sysname{} downloads only 0.48~GiB for the largest batch, compared with 5.06~GiB for E2B and 3.35~GiB for Cube.
Compared with eager downloading, on-demand fetching reduces network traffic by 95.5\% and achieves a $9.36\times$ speedup.
Fine-grained fetching and compression limit unnecessary transfers, keeping batch time nearly constant as concurrency increases.

\paragraph{Remote Memory Access.}
Figure~\ref{fig:materialization-concurrent}(b) shows that \sysname{} completes the 16-sandbox batch $4.80\times$ and $4.88\times$ faster than E2B and Cube, respectively, while downloading 3.55~GiB compared with their 18.41 and 18.91~GiB.
Startup prefetching reduces single-sandbox restore latency by 33.3\%, while background batch fetching hides remote access latency during subsequent execution, reducing page-access p99 from 58.08 to 0.62~ms at concurrency 16.

Appendix~\ref{app:eval-materialization} presents the detailed ablation of these mechanisms and adaptive download admission.

\paragraph{Local Startup.}
Since most production startups reuse locally cached state, we also restore 1--16 sandboxes from distinct or shared snapshots, each containing a 1~GiB file and a resident 1~GiB anonymous allocation.
Before measurement, we populate each platform's local persistent cache and evict host page caches.
Table~\ref{tab:local-startup} reports batch startup time, measured from the first create API invocation to the last API return.

\begin{table}[t]
    \centering
    \caption{Batch startup time (ms) from local caches at different concurrency; entries report distinct/shared snapshot results.}
    \label{tab:local-startup}
    \setlength{\tabcolsep}{2pt}
    \begin{tabular}{@{}lrrrrr@{}}
        \toprule
        Platform & 1 & 2 & 4 & 8 & 16 \\
        \midrule
        \sysname{} & 275 & 264/262 & 285/281   & 351/251   & 488/317   \\
        E2B      & 304 & 391/314 & 540/413   & 966/672   & 1914/1346 \\
        Cube     & 452 & 671/572 & 1211/1053 & 2065/1950 & 3943/3756 \\
        \bottomrule
    \end{tabular}
\end{table}

With distinct snapshots, \sysname{}'s batch time increases from 275 to 488~ms as concurrency grows from 1 to 16, yielding $3.92\times$ and $8.08\times$ speedups over E2B and Cube at concurrency 16.
Its node-wide storage daemon amortizes service setup, while pre-created VMM, network, and block-device resources shorten the startup path (\S\ref{sec:implementation}).
Clones of a shared snapshot additionally reuse the read-only memory device and its host page cache through copy-on-write mappings, reducing the 16-sandbox batch time by 35.0\% to 317~ms and increasing speedups to $4.24\times$ and $11.84\times$, respectively.

In contrast, E2B performs per-VM storage and VMM initialization; its \texttt{UFFDIO\_COPY} path also allocates and copies accessed snapshot pages separately for each VM.
Cube serializes private-volume creation through storage-engine locks.
These per-instance costs persist even for shared snapshots.

\subsection{I/O Performance}
\label{sec:eval-io}

We evaluate the execution efficiency of \sysname{}'s layered state representation by measuring I/O throughput, completion latency, and host CPU cost when accessing inherited and private state after caching data locally.

\paragraph{Methodology.}
We compare \sysname{}, E2B, and Cube against two baselines: native NVMe as a reference for underlying device performance, and a plain virtio-blk~\cite{russell2008virtio} microVM as a reference for conventional virtualized I/O without layered state management.
The latter uses the same Firecracker and guest kernel as \sysname{}.
Each sandbox is restored from a native snapshot containing a 10~GiB file.
Reads access the inherited snapshot layer, while writes overwrite disjoint 2~GiB regions in the fresh writable layer.
We cache all data locally, synchronize outstanding writes, and evict host and storage-path memory caches.

We use a single fio~\cite{fio} job with direct I/O, libaio, and huge-page buffers to issue 1~MiB sequential and 4~KiB random requests at queue depths (QD) of 1 and 32.
Read throughput is measured over fio runtime, while write throughput includes subsequent host-device writeback, tracked through device counters sampled every 5~ms.
Host CPU cost includes storage-service overhead but excludes guest vCPU time.

\begin{figure}[t]
    \centering
    \includegraphics[width=\columnwidth]{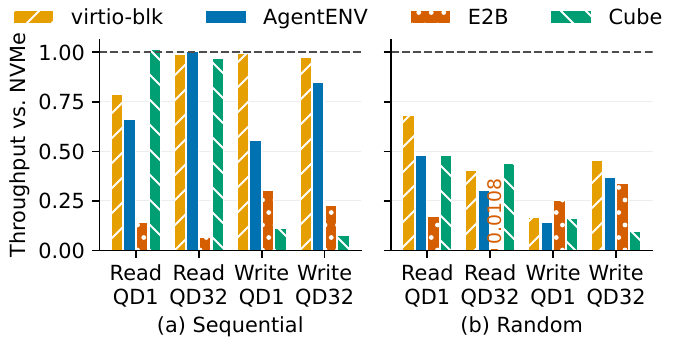}
    \caption{I/O throughput normalized to native NVMe (dashed line). Sequential and random requests are 1\,MiB and 4\,KiB, respectively. Writes include host-device writeback.}
    \label{fig:io-throughput}
\end{figure}

\paragraph{Inherited-State Reads.}
Figure~\ref{fig:io-throughput} compares I/O throughput relative to native NVMe.
\sysname{}'s sequential-read throughput reaches 3,204~MiB/s at QD32, matching plain virtio-blk (3,153~MiB/s) and Cube (3,076~MiB/s), and exceeding E2B by $15.3\times$.
Its random-read throughput increases by $16.6\times$ from QD1 to QD32, reaching 83.6~KIOPS, or $28.8\times$ that of E2B, 75\% of virtio-blk, and 70\% of Cube.

\sysname{} exploits storage parallelism through the multi-queue ublk interface and reduces physical read traffic by serving LZ4-compressed layers directly.
Compression reduces physical read traffic by 34\% for sequential reads and QD32 random reads, while QD1 random reads incur a modest $1.70\times$ read amplification.
In comparison, E2B's block-by-block overlay processing limits its sequential-read throughput to approximately 210~MiB/s at both queue depths, while its buffered random-read path incurs $12.5$--$16.8\times$ read amplification.
Compared with Cube, which incurs approximately unit read amplification, \sysname{} achieves comparable sequential-read bandwidth transferring fewer physical bytes.

Table~\ref{tab:io-read-latency} further demonstrates the efficiency and scalability of \sysname{}'s concurrent read path.
At QD1, \sysname{} matches Cube's median latency and is $3.3\times$ faster than E2B.
Increasing QD from 1 to 32 raises \sysname{}'s p99 latency by only $2.37\times$, compared with $3.77\times$ for Cube and $21.3\times$ for E2B.
At QD32, \sysname{} maintains a p99 latency of 635~$\mu$s, within 7\% of virtio-blk and 42\% and 97\% lower than those of Cube and E2B, respectively.
\sysname{} thus scales read throughput while maintaining low tail latency directly over compressed snapshot layers.

\begin{table}[t]
    \centering
    \caption{4~KiB random-read completion latency ($\mu$s), reported as p50 / p99.}
    \label{tab:io-read-latency}
    \ifacm
    \setlength{\tabcolsep}{5pt}
    \else
    \setlength{\tabcolsep}{4pt}
    \fi
    \begin{tabular}{@{}lrrrr@{}}
        \toprule
        QD & virtio-blk & \sysname{} & E2B & Cube \\
        \midrule
        1  & 132 / 224 & 194 / 268 & 635 / 856 & 194 / 289 \\
        32 & 245 / 594 & 375 / 635 & 10,289 / 18,219 & 210 / 1,090 \\
        \bottomrule
    \end{tabular}
\end{table}

\paragraph{Private-State Writes.}
\sysname{} absorbs writes in its uncompressed private upper, avoiding the compression and reconstruction of immutable snapshot blocks during execution.
Although E2B's buffered writes achieve lower QD1 completion latency, \sysname{} delivers twice its writeback-inclusive sequential throughput (844 versus 423~MiB/s).
As queue depth increases to 32, \sysname{}'s sequential- and random-write throughput scales by $2.45\times$ and $8.79\times$ to 2,068~MiB/s and 88.8~KIOPS, respectively.
These are $4.38\times$ and $1.22\times$ E2B, $11.1\times$ and $3.67\times$ Cube, and 87\% and 81\% of virtio-blk.

Cube's WAL-based write path and background object reconstruction generate $4.12$--$5.07\times$ local write traffic, in addition to object-store uploads, whereas \sysname{} maintains approximately unit write amplification across all four write workloads.
By separating mutable execution state from immutable layers, \sysname{} avoids such reconstruction overhead during execution.

\paragraph{CPU Efficiency.}
At QD32, \sysname{} consumes 23.2~$\mu$s of host CPU time per random read, 93\% and 78\% less than E2B and Cube, respectively, and 1.18~ms per sequential read, $13.0\times$ less than E2B.
Relative to plain virtio-blk (0.155~ms per request), the additional CPU consumption primarily comes from extent resolution and decompression.
Moreover, \sysname{} consumes only 0.06--0.07 host cores when idle, compared with 8.18 cores continuously occupied by Cube's polling-based storage target, leaving more CPU capacity for concurrent sandbox execution.
Full results are presented in Appendix~\ref{app:eval-io-cpu}.

\subsection{Memory Reclamation}
\label{sec:eval-memory-reclamation}

\begin{figure}[t]
    \centering
    \includegraphics[width=\columnwidth]{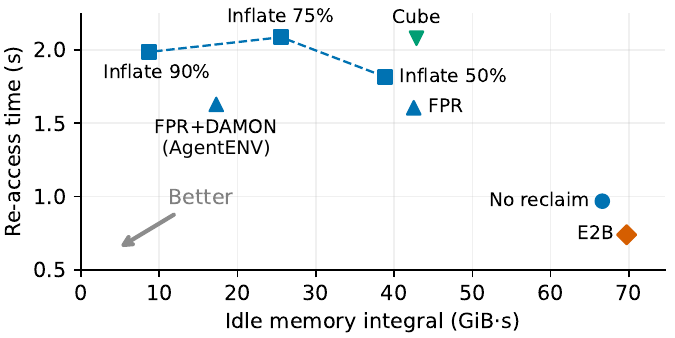}
    \caption{Cumulative host memory residency during a 30~s low-demand phase versus working-set recovery time, including balloon deflation. The dashed line connects the three balloon inflation targets.}
    \label{fig:memory-reclamation}
\end{figure}

We evaluate how closely memory residency tracks demand and the cost of restoring the working set after reclamation.

\paragraph{Methodology.}
The workload populates 1~GiB of anonymous memory and writes and syncs a 1~GiB file, then unmaps the anonymous allocation and accesses only a separate 64~MiB hot set.
After 30~s, the workload reallocates and touches the anonymous pages and rereads the file.
We compare no reclamation, balloon inflation to 50\%, 75\%, and 90\% of guest RAM, free-page reporting (FPR), and FPR with \texttt{DAMON\_RECLAIM}.
E2B and Cube use their native memory-management policies.
Figure~\ref{fig:memory-reclamation} compares cumulative host memory residency (integrated RSS plus HugeTLB during the low-demand phase) and working-set recovery time, including balloon deflation where applicable.

\paragraph{Results.}
FPR releases 0.96~GiB of freed guest memory while retaining the 1~GiB file cache.
DAMON additionally evicts cold file-backed pages, more than doubling reclaimed memory to 1.99~GiB and reducing cumulative residency by 74\% relative to no reclamation, with only 23~ms of additional recovery time over FPR alone.
The primary recovery cost comes from reestablishing host memory backing, with anonymous allocation and first-touch time increasing from 0.49 to 1.10~s.

Increasing the balloon inflation target from 50\% to 90\% progressively reduces cumulative residency by 78\%, with recovery taking 1.82--2.09~s.
Without reducing guest memory capacity, FPR+DAMON achieves both lower cumulative residency and shorter recovery time than inflation at 50\% and 75\%, and matches the reclamation amount of inflation at 90\% while shortening recovery by 18\% (1.63 versus 1.98~s).

Cube's native FPR policy reclaims 0.93~GiB while retaining the file cache, yielding cumulative residency comparable to \sysname{} with FPR alone.
E2B retains all physical memory throughout the low-demand phase, achieving the fastest recovery (0.74~s) at the cost of the highest cumulative residency (69.7~GiB$\cdot$s).
Reclaiming free pages and cold cache with FPR+DAMON reduces \sysname{}'s cumulative residency by 60\% and 75\% compared with Cube and E2B, respectively.

\section{Related Work}
\label{sec:related-work}

\paragraph{Agent Sandboxes.}
Agentic exploration motivates efficient branching and rollback~\cite{antoniades2025swe,xu2025systemsfoundationsagenticexploration}.
DeltaBox accelerates intra-VM rollback and branching through resident process templates~\cite{dong2026deltabox}. Sandman manages Kubernetes sandbox provisioning and reuse, but keeps rollout resources allocated between tool calls~\cite{yan2026sandman}. \sysname{} decouples persistent execution state from resource allocation through incremental checkpointing and on-demand restoration.
DSec combines layered storage, resource reclamation, and training-aware lifecycle management, adopting parts of \sysname{}'s underlying storage architecture and implementation~\cite{huang2026deepseek}.
While DSec focuses on large-scale sandbox infrastructure and its co-design with RL training frameworks, we study state elasticity for agent workloads, integrating incremental preservation, low-latency access, and activity-aware resource reclamation.

\paragraph{Stateful Serverless Computing.}
Cloudburst supports low-latency mutable application state~\cite{sreekanti2020cloudburst}, and Beldi provides transactional, fault-tolerant function composition~\cite{zhang2020beldi}.
While these systems manage application-defined state across function invocations, agent workloads construct workflows at runtime over an evolving execution environment.
\sysname{} transparently preserves this environment across tool calls and adjusts resources to demand.

\paragraph{Checkpointing and Fast Restore.}
Remus overlaps checkpoint transfer with execution for VM failover~\cite{cully2008remus}.
SnowFlock lazily transfers clone memory~\cite{lagar2009snowflock}, and Mitosis uses RDMA for remote container forks~\cite{wei2023mitosis}.
Catalyzer and SEUSS reuse initialized state~\cite{du2020catalyzer,cadden2020seuss}; REAP and FaaSnap optimize snapshot loading through working-set prefetching and paging~\cite{ustiugov2021benchmarking,ao2022faasnap}.
\sysname{} applies these principles to changing rollout checkpoints in object storage, combining startup prefetching with background transfer and foreground I/O priority to reduce subsequent execution stalls.

\paragraph{Remote Image Distribution.}
Slacker, DADI, and CoFS fetch container images on demand~\cite{harter2016slacker,li2020dadi,wang2026cofs}; FaaSNet distributes images through peer-to-peer trees~\cite{wang2021faasnet}.
\sysname{} builds on DADI's layered image format to serve both disk and saved memory, using on-demand fetching for sparse disk accesses and prefetching plus background transfers for latency-sensitive memory faults.

\paragraph{Memory Sharing and Reclamation.}
RainbowCake caches reusable container layers~\cite{yu2024rainbowcake}, and Medes deduplicates sandbox memory~\cite{saxena2022medes}.
TrEnv-X shares environments and memory templates through CXL/RDMA-backed pools~\cite{huang2026trenv}.
\sysname{} shares inherited snapshot pages through the host page cache with private writes and combines page reclamation during execution with lightweight VM release and restoration across idle gaps.

\section{Conclusion}

We present \sysname{}, a microVM-based sandbox platform that achieves state elasticity through incremental state preservation, low-latency state access, and adaptive resource reclamation.
\sysname{} achieves up to $42.0\times$ the peak rollout throughput of existing microVM-based sandbox platforms.
Its production deployment at Moonshot AI, serving tens of millions of rollouts for Kimi K3 and K3.1 training, demonstrates the effectiveness of state elasticity at scale.

\ifacm
  \bibliographystyle{ACM-Reference-Format}
\else
  \bibliographystyle{plain}
\fi
\bibliography{references}

\clearpage
\appendix
\section{Additional Evaluation Results}

We supplement the state preservation and access results using the same testbed and baselines as in \S\ref{sec:evaluation}.

\subsection{Effect of Preexisting State Size}
\label{app:eval-preexisting}

We measure how inherited state size affects snapshot and pause API latency at a fixed amount of new changes.
With disk and memory deltas fixed at 64~MiB each, we vary the preexisting disk data from 1 to 16~GiB and memory state from 128~MiB to 2~GiB.

Across both sweeps, \sysname{}'s median snapshot latency remains within 427--443~ms and E2B's within 1.65--1.81~s, while Cube's latency increases from 6.78 to 10.15~s and from 7.87 to 11.33~s, respectively.
Cube's latency variation is consistent with its volume-export path, which resolves chunk references across snapshot layers, including inherited disk and memory state.
Pause exhibits a similar pattern: \sysname{}'s median latency remains within 164--187~ms and E2B's within 0.414--0.435~s, while Cube's latency increases from 2.28 to 2.54~s and from 2.63 to 3.00~s, respectively.
Overall, \sysname{} maintains consistently low snapshot and pause latencies across varying amounts of inherited state.

\subsection{Incremental Snapshot Storage}
\label{app:eval-storage}

\begin{figure}[t]
    \centering
    \includegraphics[width=\columnwidth]{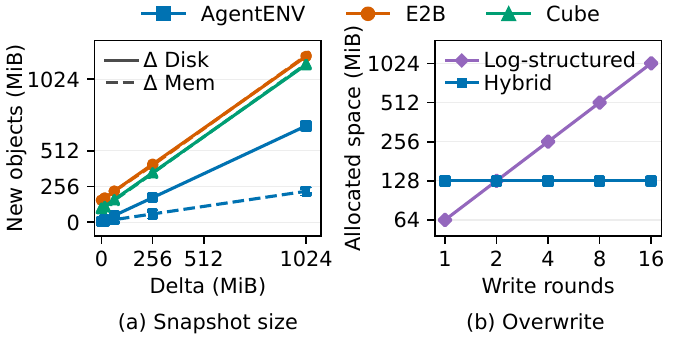}
    \caption{(a) Incremental snapshot storage versus disk (solid) and memory (dashed) delta. (b) Allocated space in \sysname{}'s private writable upper during repeated overwrites of a 64~MiB range.}
    \label{fig:preservation-footprint}
\end{figure}

We measure the additional storage required to preserve each delta, including disk, memory, and metadata.
Disk and memory changes are swept separately from 0 to 1~GiB using the synthetic contents described in \S\ref{sec:evaluation}.
Figure~\ref{fig:preservation-footprint}(a) reports the resulting incremental snapshot footprints.
At a 1~GiB disk delta, \sysname{} stores 689.5~MiB, compared with 1,186.6~MiB for E2B and 1,127.1~MiB for Cube; at a 1~GiB memory delta, the corresponding footprints are 221.7, 1,192.2, and 1,132.1~MiB.
\sysname{}'s lower slopes come from compressing the sealed disk and memory deltas, whose growth closely follows their incompressible fractions.
E2B exports dirty ranges uncompressed by default, while Cube stores uncompressed 1~MiB chunks; their footprints therefore grow approximately with the logical delta.
Runtime memory additionally separates the curves at small deltas: at zero disk delta, the three platforms store 5.2, 158.2, and 101.1~MiB, respectively.

\subsection{Writable-Upper Space under Overwrites}

To measure writable-upper space amplification, we repeatedly overwrite the same 64~MiB disk region with different incompressible pseudorandom data in each round, comparing the hybrid upper against a purely log-structured upper.
Figure~\ref{fig:preservation-footprint}(b) shows that the log-structured upper grows linearly from 64.1 to 1,026.0~MiB as cumulative writes increase from 64~MiB to 1~GiB.
In contrast, the hybrid upper maintains a constant allocation of 128.0~MiB, including fixed preallocation and metadata overhead.
These results demonstrate that the hybrid write path bounds space amplification under repeated overwrites, decoupling the upper's footprint from cumulative write volume.

\subsection{Remote State Access Ablation}
\label{app:eval-materialization}

We isolate the effects of on-demand transfer and latency hiding using the remote workloads and measurement window in \S\ref{sec:eval-materialization}.
We compare E2B and Cube with four \sysname{} configurations: \textit{Eager-download} retrieves all initial layers before restoring; \textit{On-demand} fetches state upon access; \textit{Prefetch} additionally prefetches the profiled startup working set; and \textit{Prefetch-batch} further enables background fetching in 16~MiB chunks.
The latter two apply only to memory.

\begin{figure}[t]
    \centering
    \includegraphics[width=\columnwidth]{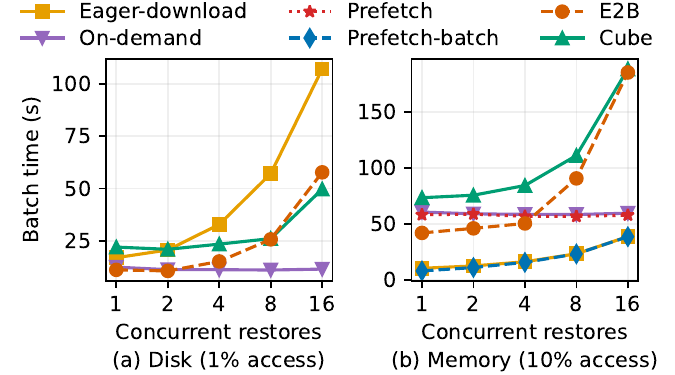}
    \caption{Concurrent restores and execution over a shared 1~Gbps link with 50~ms RTT. Batch time includes restore and random access to (a) 1\% of a 1~GiB file or (b) 10\% of a 1~GiB memory allocation. \textit{Eager-download}, \textit{On-demand}, \textit{Prefetch}, and \textit{Prefetch-batch} denote \sysname{} configurations, with the latter two applicable only to memory.}
    \label{fig:materialization-ablation}
\end{figure}

\paragraph{On-Demand Disk Fetching.}
Figure~\ref{fig:materialization-ablation}(a) shows that on-demand fetching keeps batch time within 11.00--12.37~s as concurrency increases, whereas eager-download grows from 16.89 to 107.06~s.
With 16 concurrent sandboxes, on-demand achieves a $9.36\times$ speedup over eager-download by reducing downloads by 95.5\% (from 10.81 to 0.48~GiB).
It also outperforms E2B and Cube by $5.04\times$ and $4.34\times$, respectively, as the two baselines download 5.06 and 3.35~GiB.
\sysname{} fetches compressed 256~KiB cache blocks, whereas E2B and Cube fetch uncompressed data in 4~MiB and 1~MiB units, respectively.
Finer-grained fetching limits unnecessary transfers of neighboring data, while compression further reduces network traffic, allowing \sysname{} to sustain nearly constant batch time under increasing concurrency.

\paragraph{Hiding Memory Access Latency.}
On-demand memory fetching also scales well with concurrency, but batch time remains around 60~s (Figure~\ref{fig:materialization-ablation}(b)).
Startup prefetching reduces single-sandbox restore latency by 33.3\% (from 10.03 to 6.69~s), yet subsequent accesses outside the profiled working set keep batch time at 58.06~s.

Randomly accessing 10\% of 4~KiB pages touches nearly every 256~KiB cache block, leaving little opportunity for on-demand transfer.
By pipelining transfers ahead of demand rather than serializing remote round trips, background batch fetching achieves speedups of $7.56\times$ and $1.54\times$ at concurrencies of 1 and 16, respectively.
For the largest batch, page-access p99 drops from 58.08 to 0.62~ms while download volume remains essentially unchanged at 3.55~GiB.

At high concurrency, prefetch-batch approaches eager-download performance as both become bandwidth-bound.
With 16 concurrent sandboxes, E2B and Cube download 18.41 and 18.91~GiB, respectively, compared with \sysname{}'s 3.55~GiB.
Prefetch-batch consequently completes the batch $4.80\times$ and $4.88\times$ faster than E2B and Cube, respectively.

\paragraph{Admission Gate Ablation.}
We disable adaptive download admission and startup priority while retaining the other prefetch-batch mechanisms in a separate experiment.
As shown in Table~\ref{tab:materialization-qos}, at concurrency 16, admission gate reduces median restore latency by 14.2\% and median page-access latency by 48.2\%, at the cost of increasing batch time by 7.7\% and page-access p99 by 34.6\%.
Although download volume remains nearly unchanged, the number of remote range requests doubles from 3,413 to 6,951.
Prioritizing foreground transfers accelerates restore and common-case accesses but delays background downloads, exposing more subsequent accesses to fine-grained remote fetching.
Admission gate thus trades bulk download efficiency for startup responsiveness and lower common-case access latency.

\begin{table}[t]
    \centering
    \caption{Admission gate ablation for memory fetching with Prefetch-batch. Entries report adaptive download admission and startup priority enabled/disabled; $N$ is concurrency.}
    \label{tab:materialization-qos}
    \setlength{\tabcolsep}{4pt}
    \begin{tabular}{@{}rrrrr@{}}
        \toprule
        $N$ & Restore (s) & Batch (s) & Page p50 ($\mu$s) & Page p99 ($\mu$s) \\
        \midrule
        1  & 4.66/4.65 & 10.64/10.53 & 12.74/11.71 & 636/614 \\
        2  & 5.67/6.57 & 11.96/11.25 & 18.03/18.26 & 558/415 \\
        4  & 6.53/7.50 & 16.18/14.21 & 18.28/21.19 & 553/410 \\
        8  & 5.54/6.10 & 24.26/22.43 &  6.44/20.23 & 645/495 \\
        16 & 6.41/7.46 & 40.97/38.05 &  9.51/18.37 & 954/708 \\
        \bottomrule
    \end{tabular}
\end{table}

\subsection{I/O CPU Efficiency}
\label{app:eval-io-cpu}

\begin{figure}[t]
    \centering
    \includegraphics[width=\columnwidth]{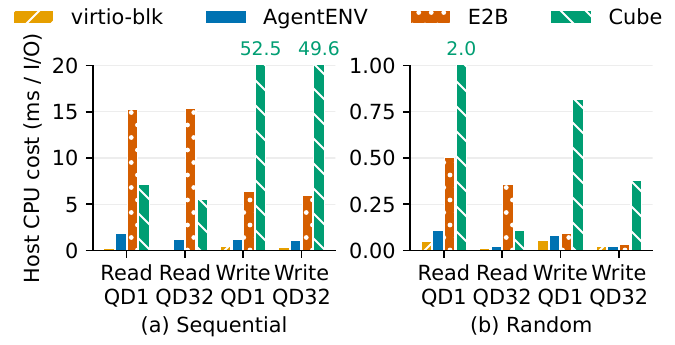}
    \caption{Host CPU time per completed I/O, including fixed storage-service costs and excluding guest vCPU time. Values exceeding the axis limits are annotated.}
    \label{fig:io-cpu}
\end{figure}

\sysname{} combines high I/O throughput with low host CPU cost (Figure~\ref{fig:io-cpu}).
At QD32, \sysname{} consumes 23.2~$\mu$s of host CPU time per random read, 93\% less than E2B and 78\% less than Cube.
Its sequential-read path consumes 1.18~ms per 1~MiB request, $13.0\times$ less than E2B.
Relative to plain virtio-blk (0.155~ms per request), the additional CPU consumption is concentrated in the ublk backend, which resolves layer extents, reads compressed blocks, and decompresses their contents.

When idle, \sysname{}'s storage path consumes only 0.06--0.07 host cores, whereas Cube's polling-based storage target continuously occupies approximately 8.18 cores.
This fixed cost, combined with Cube's low write throughput, raises its CPU cost to 49.6~ms per sequential write at QD32, $47.9\times$ \sysname{}'s 1.04~ms.
By processing I/O concurrently with minimal idle overhead, \sysname{} leaves more host CPU capacity available for concurrent sandbox execution, particularly for intermittent agent workloads.

\end{document}